%% file: prb_4.tex
\documentclass[
    aps,
    prb,
    reprint,
    amsmath,
    amssymb,
    superscriptaddress,nobalancelastpage
]{revtex4-2}
\usepackage{booktabs}
\usepackage{graphicx}
\usepackage{bm}
\usepackage{dcolumn}
\usepackage{color}

\begin{document}

\title{Microscopic Origin of Avoided Crossings and Tunable Spin Hall Response in Bilayer Altermagnet Ni$_2$I$_4$}


\author{Ajit Singh Jhala}
\email{jpfdesmphysics@gmail.com}
\affiliation{
Department of Physics,
Visvesvaraya National Institute of Technology,
Nagpur 440010, India
}

\author{Poorva Singh}
\email{poorvasingh@phy.vnit.ac.in}
\affiliation{
Department of Physics,
Visvesvaraya National Institute of Technology,
Nagpur 440010, India
}



\begin{abstract}

We investigate bilayer Ni$_2$I$_4$ as a compensated A-type altermagnet using
first-principles calculations, spin-group symmetry analysis, and a
symmetry-constrained multiorbital Slater--Koster model. First-principles total-energy calculations reveal that the A-type antiferromagnetic (AFM) configuration is energetically favored among the magnetic configurations considered, characterized by ferromagnetic alignment within each layer and antiparallel alignment between the layers.
In the absence of spin--orbit coupling (SOC), the antiunitary spin-group operation $\mathrm{T}C_{2(110)}$ enforces degeneracy along the Brillouin-zone diagonals $\Gamma$--$M$ while allowing nonrelativistic spin splitting along $\Gamma$--$X$ and $\Gamma$--$Y$. Along these spin-split directions, the electronic bands exhibit avoided crossings involving hybridized Ni $3d_{xy}$, $3d_{xz}$, $3d_{yz}$, and I $5p_x$, $5p_y$ states, as revealed by orbital-resolved first-principles calculations. A Slater--Koster model fitted to the $\Gamma$--$X$ dispersion reproduces the avoided-crossing features, while the corresponding $\Gamma$--$Y$ bands follow from symmetry without independent refitting. The avoided crossings originate from interlayer hybridization, while staggered exchange modifies the orbital character of the electronic states, resulting in different effective couplings and unequal gaps in the two spin channels. The interlayer
origin of this feature is further verified by systematically varying both the
interlayer hopping strength in the tight-binding model and the physical layer
separation in first-principles calculations: compression enhances the
spin-resolved gaps, while increasing the separation suppresses them. With SOC, the relativistic magnetic symmetry forbids a net linear anomalous Hall response while allowing a finite spin Hall response. First-principles Wannier-based calculations reveal that the spin Hall conductivity, \(\sigma_{xy}^{z}\), is strongly enhanced upon lowering the Fermi level, reaching values of order \(10^1\)–\(10^2\) \((\hbar/e)\,\mathrm{S\,cm^{-1}}\) on the hole-doped side.
Our results establish a microscopic and tunable interlayer-hybridization
mechanism for the nonrelativistic avoided crossing and reveal a
symmetry-controlled separation between charge and spin Hall responses in
bilayer altermagnetic Ni$_2$I$_4$.

\end{abstract}

\maketitle


\section{Introduction}
\label{sec:introduction}

Collinear magnets are conventionally divided into ferromagnets, which possess
a finite net magnetization, and antiferromagnets, in which oppositely oriented
sublattice moments compensate~\cite{neel}. In a conventional collinear
antiferromagnet, a translation or inversion that exchanges the opposite-spin
sublattices, combined with spin reversal, constrains the nonrelativistic bands
to be spin degenerate at the same momentum. A distinct form of magnetic order, known as altermagnetism, evades this constraint because the opposite-spin sublattices are related by a proper or improper crystal rotation, possibly supplemented by a translation. The corresponding band relation is therefore
$\epsilon(s,\mathbf{k})=\epsilon(-s,\mathbf{k}')$,
where $s$ labels the spin and $\mathbf{k}'$ is obtained from
$\mathbf{k}$ by a spatial symmetry operation exchanging the
opposite-spin sublattices.~\cite{hayami2019momentum,yuan2020giant,yuan2021prediction,
vsmejkal2022beyond}. This symmetry distinction produces a sign-changing
momentum-dependent spin splitting without spin--orbit coupling (SOC), despite
the vanishing net magnetization~\cite{vsmejkal2022emerging,
cheong2025classification}.

The coexistence of magnetic compensation and spin-split electronic states
makes altermagnets attractive for spin-dependent transport without the large
stray fields of ferromagnets~\cite{vsmejkal2022emerging}. With SOC, the
magnetic crystal symmetry becomes decisive for transverse transport, as
antiunitary symmetries can enforce the cancellation of Berry curvature
contributions across the Brillouin zone~\cite{smejkal,fakhredine2023interplay}.
In particular, pure $d$-wave altermagnets preserving combined
$C_4\mathcal{T}$ symmetry can exhibit quadrupolar or higher-order
multipolar Berry-curvature distributions in momentum space, resulting in
a vanishing linear anomalous Hall conductivity despite broken
time-reversal symmetry~\cite{mukherjee2026secondorder}.
A vanishing total Hall conductivity does not, however, imply vanishing
momentum- or layer-resolved Berry curvature; symmetry-related layers
can carry finite contributions of opposite sign, and a spin Hall
response may remain allowed~\cite{sinova2015,wang2025layerhall}. This distinction is particularly
relevant in two-dimensional bilayers, where stacking, interlayer coupling,
and perpendicular electric fields provide direct control over the spin,
orbital, and layer composition of the
bands~\cite{pan2024stacking,qi2024spinlayer,zhang2024gate}.

One possible route to realizing bilayer altermagnetism is through an A-type antiferromagnetic configuration, in which each layer exhibits ferromagnetic ordering, while the two layers are coupled antiferromagnetically. Previous symmetry analysis has identified 17 layer groups (Nos.~8--10, 19--22, 50, 53--54, 57--60, 67--68, and 76), including $p\bar{4}m2$ (No.~59), that can support intrinsic A-type bilayer altermagnetism~\cite{zeng2024bilayer}. However, belonging to one of these layer groups alone does not guarantee altermagnetism, as its realization also requires an appropriate magnetic configuration. Moreover, the magnitude of the resulting spin splitting and its microscopic origin depend on the electronic structure and interlayer interactions. Electronic states of a given spin can extend across both layers despite their opposite magnetizations. Near the avoided crossing below the Fermi level, interlayer and ligand-mediated hybridization mix electronic states with different orbital and layer characters.

A microscopic account must therefore connect three levels of description:
the spin-group operations that enforce relations between bands, the
orbital-resolved hopping paths that produce the nonrelativistic dispersion,
and the SOC-induced reconstruction that governs the transport properties.
First-principles calculations provide the electronic band dispersions and their orbital and layer projections, while a symmetry-constrained multiorbital tight-binding Hamiltonian helps identify the relevant hybridization channels.~\cite{brinkman1966theory,litvin1974spin,xiao2024spin,slater1954,
fang2015abinitio,konschuh2010tightbinding}. This approach also distinguishes symmetry-protected band features from those arising from microscopic interactions, without introducing an assumed momentum-dependent exchange term or avoided crossing.

In this work, we apply this approach to bilayer Ni$_2$I$_4$ in an A-type antiferromagnetic configuration.
Its tetragonal structure which remain largely unexplored has  layer group
$p\bar{4}m2$ (No.~59), and point group $D_{2d}$. First-principles calculations and nonrelativistic spin-group analysis show that, without SOC, the opposite-spin bands are degenerate along $\Gamma$--M but split along the axial $\Gamma$--X and $\Gamma$--Y directions; the two axial dispersions are related by the antiunitary $\mathcal{T}C_{2,(110)}$ operation. In addition to this spin splitting, the non-SOC band structure exhibits avoided crossings along both axial directions, where the bands approach each other but remain separated by a finite gap. Orbital-resolved first-principles calculations reveal that the avoided crossings involve hybridized Ni $d_{xz}$, $d_{yz}$, and $d_{xy}$ and I $p_x$ and $p_y$ states. We therefore construct a symmetry-constrained Slater–Koster tight-binding model that explicitly includes both Ni $d$ and I $p$ orbitals to identify the intralayer and interlayer hybridization channels responsible for the avoided crossings and the different gap sizes in the two spin channels. We finally examine how the SOC modifies these bands and analyse the intrinsic anomalous hall conductivity. The resulting picture connects the
altermagnetic spin splitting, ligand-assisted hybridization, and Hall-response
constraints within a single microscopic framework.
\begin{figure}
\includegraphics[width = \linewidth]{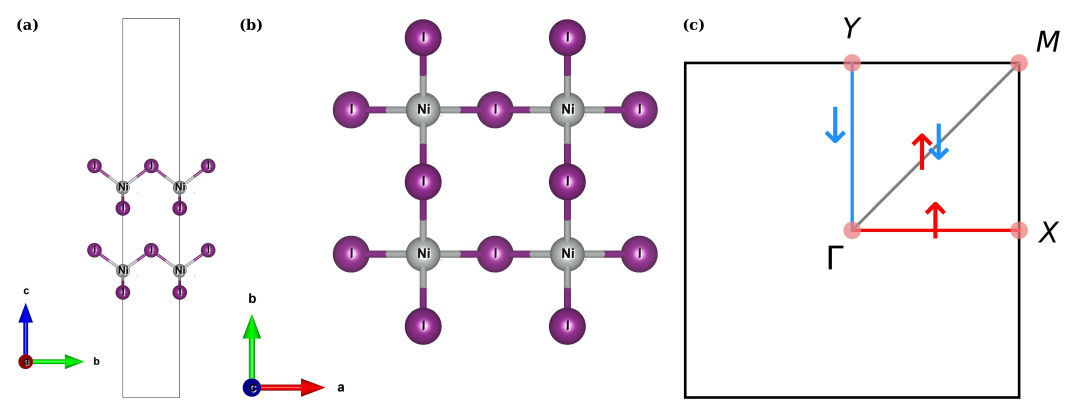}

\caption{
Crystal structure and Brillouin-zone schematic of bilayer Ni$_2$I$_4$.
(a) Side view of the bilayer structure, showing the two Ni--I layers
separated along the out-of-plane direction. (b) Top view of the tetragonal
Ni--I lattice. (c) Schematic two-dimensional Brillouin zone with the
high-symmetry points $\Gamma$, $X$, $Y$, and $M$. The red and blue arrows
indicate the opposite spin characters along $\Gamma$--$X$ and
$\Gamma$--$Y$, respectively, while the $\Gamma$--$M$ diagonal represents
the spin-degenerate direction where the two spin channels coincide.
}
\end{figure}


\section{Computational Details}

The first-principles calculations were performed based on density functional
theory (DFT) using the projector augmented-wave (PAW) method as implemented
in the Vienna \textit{Ab initio} Simulation Package (VASP)
\cite{kresse1996,kresse1999}. The generalized gradient approximation (GGA)
within the Perdew--Burke--Ernzerhof (PBE) form was used for the
exchange-correlation functional \cite{perdew1996}. The plane-wave cutoff
energy was set to 500 eV. The convergence thresholds of $10^{-6}$ eV for
energy and $0.01$ eV\,\AA$^{-1}$ for force were adopted. The Brillouin-zone
integration was sampled using a $\Gamma$-centered $12\times12\times1$
$k$-point mesh \cite{monkhorst1976}. Periodic boundary conditions and a
vacuum space of 20 \AA{} along the $z$ direction were applied to avoid
interactions between two adjacent images. The semi-empirical DFT-D2 method
was employed to account for van der Waals interactions in bilayer structures
\cite{grimme2006}. Phonon spectra were calculated using density functional
perturbation theory as implemented in the PHONOPY package
\cite{togo2008}. Ab initio molecular dynamics (AIMD) simulations were
performed in a canonical ensemble with a Nos\'e--Hoover thermostat
\cite{martyna1992}. The maximally localized Wannier functions (MLWFs) were
constructed via the WANNIER90 code \cite{mostofi2008}. The spin hall conductivity (SHC) is calculated 
using the WannierTools code \cite{wu2018}.


\section{Results and Discussion}
The structural model of bilayer Ni$_2$I$_4$ belongs to the tetragonal layer group $p\bar{4}m2$ (No.~59), with crystallographic point group $\bar{4}m2$ ($D_{2d}$).

Among such systems, the bilayer Ni$_2$I$_4$ structure represents a promising platform for realizing altermagnetism, particularly in its AA-stacked tetragonal phase. While the hexagonal phase has been more extensively studied in the literature \cite{linzeli,jyotirsh}, the tetragonal phase remains relatively unexplored despite its stability, as indicated by databases such as BiDB \cite{Pakdel2024} and further supported by our phonon, and \textit{ab initio} molecular dynamics analysis.

\begin{figure}[t]
\centering
\begin{minipage}[t]{0.48\columnwidth}
  \centering
  \textbf{(a)}\par
  \includegraphics[width=\linewidth]{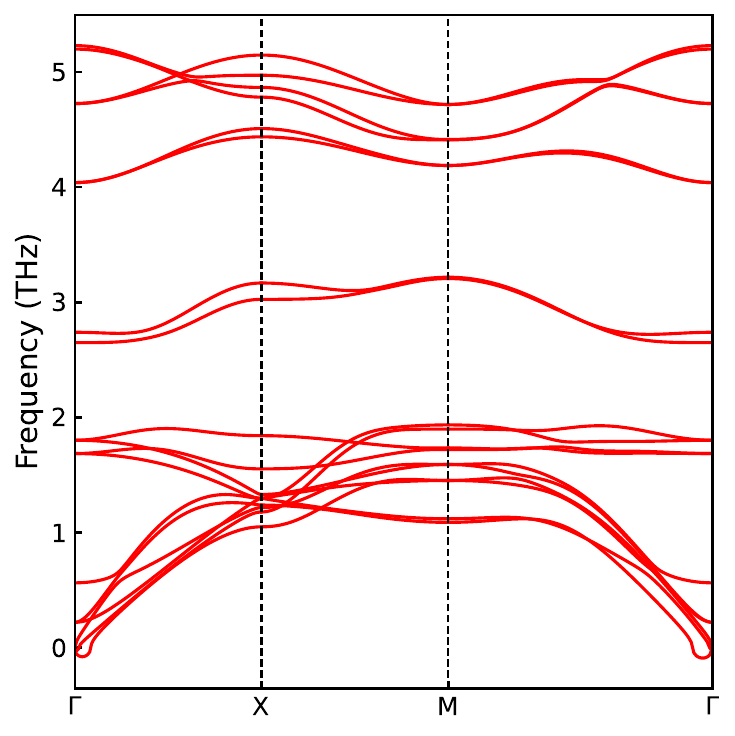}
\end{minipage}\hfill
\begin{minipage}[t]{0.50\columnwidth}
  \centering
  \textbf{(b)}\par
  \includegraphics[width=\linewidth]{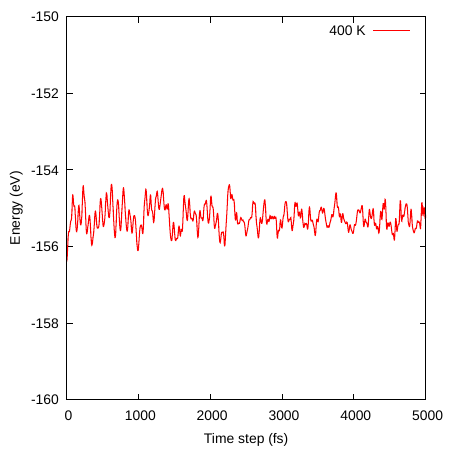}
\end{minipage}
\caption{(a) Phonon dispersion and (b) AIMD energy evolution
of bilayer Ni$_2$I$_4$.}
\label{fig:stability}
\end{figure}

To confirm the dynamical stability of bilayer Ni$_2$I$_4$, the phonon
dispersion was calculated using a $3\times3\times1$ supercell, as shown in
Fig.~\ref{fig:stability}. No significant imaginary phonon modes are observed
throughout the Brillouin zone, except for a very small imaginary frequency
in the vicinity of the $\Gamma$ point. Similar weak imaginary modes near
$\Gamma$ have also been reported for other two-dimensional materials
\cite{zolyomi2014,ozdamar2018,jing2026ninbse2}. The small imaginary frequencies near $\Gamma$ may arise from numerical errors associated with the out-of-plane acoustic (ZA) mode, which is common in two-dimensional materials~\cite{chen2021}. Thus, the phonon results suggest that bilayer Ni$_2$I$_4$ is dynamically stable.

To evaluate the thermal stability of bilayer Ni$_2$I$_4$, \textit{ab initio}
molecular dynamics (AIMD) simulations were performed using a
$4\times4\times1$ supercell at 400~K for 5~ps, with a time step of 1~fs, as
shown in Fig.~\ref{fig:stability}. No bond breaking or structural reconstruction
is observed in bilayer Ni$_2$I$_4$ after heating. Moreover, the total-energy
fluctuations remain small throughout the simulation, indicating good thermal
stability of the bilayer structure at 400~K.

 The A-type antiferromagnetic order, in which the Ni moments are aligned parallel within each layer and antiparallel between the layers. DFT total-energy calculations further confirm the antiferromagnetic ground
state of the bilayer. The AFM configuration is lower in energy than the
corresponding FM state by approximately $21.5$ meV per unit cell. Moreover,
the AFM state is nearly magnetically compensated, whereas the FM configuration
exhibits a net magnetic moment of about $3.47\,\mu_{\mathrm{B}}$ per unit cell.
These results establish the energetic preference for the compensated AFM
ordering in bilayer Ni$_2$I$_4$. 
   This layer group is compatible with A-type bilayer altermagnetism \cite{zeng2024bilayer, zeng2026classification}.
In our bilayer Ni$_2$I$_4$ system, the nonrelativistic magnetic
symmetry can be described using spin-group operations
$[R_s\parallel R_r]$, where $R_s=1$ preserves the collinear
spin polarization and $R_s=-1$ reverses it, while $R_r$
represents the spatial symmetry operation
~\cite{brinkman1966theory,litvin1974spin,litvin1977spin,Yu2026FindSpinGroup}.

The spin-preserving operations are
$[1\parallel\{E,m_{100},m_{010},C_{2z}\}]$,
whereas the oppositely polarized layers are related by
$[-1\parallel\{\bar{C}_{4z}^{\pm},C_{2(110)},
C_{2(1\bar{1}0)}\}]$.

\begin{figure}[t]
    \centering
    \resizebox{0.75\linewidth}{!}{%
        \input{orbital_new1_t}
    }

\caption{Orbital mapping between the two magnetic layers of bilayer Ni$_2$I$_4$ in the non-SOC limit. The lower layer (blue, spin-down) and upper layer (red, spin-up) are related by the antiunitary operations $\mathcal{T}C_{2(110)}$ and $\mathcal{T}C_{2(1\bar{1}0)}$. Under $\mathcal{T}C_{2(110)}$, the Ni $d_{xz}$ and $d_{yz}$ orbitals are interchanged, $d_{xz}^{L}\rightarrow -d_{yz}^{U}$ and $d_{yz}^{L}\rightarrow -d_{xz}^{U}$, whereas $d_{xy}^{L}\rightarrow d_{xy}^{U}$. Similarly, the I $p_x$ and $p_y$ orbitals are interchanged, $p_x^{L}\rightarrow p_y^{U}$ and $p_y^{L}\rightarrow p_x^{U}$. The arrows indicate the symmetry relations between the corresponding lower- and upper-layer orbitals, while the coordinate axes define the common orbital orientation.}

    \label{fig:orbit}
\end{figure}
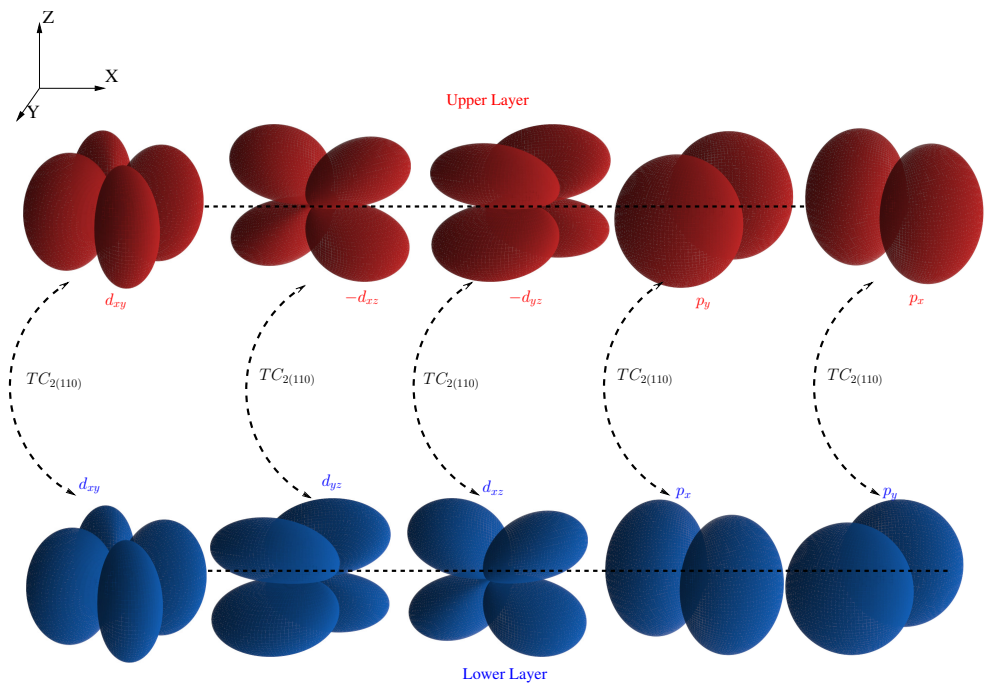

The corresponding layer-orbital mapping is illustrated
in Fig.~\ref{fig:orbit}.
.

For a spin-reversing symmetry, the band energies satisfy
$\epsilon(s,\mathbf{k})=\epsilon(-s,\mathbf{k}')$, where
$\mathbf{k}'$ is the symmetry-related momentum. This symmetry
enforces opposite-spin degeneracy when $\mathbf{k}'$ and
$\mathbf{k}$ are equivalent modulo a reciprocal lattice vector.
Here, $C_{2(110)}$ exchanges $k_x$ and $k_y$, leaving each point
along $\Gamma$--$M$ unchanged while mapping $\Gamma$--$X$
onto $\Gamma$--$Y$.Thus, opposite-spin degeneracy
is protected along $k_x=k_y$, while splitting is allowed along $\Gamma$--$X$
and $\Gamma$--$Y$. Together with $C_{2(1\bar{1}0)}$, this yields nodal diagonals
at $k_x=\pm k_y$ and the characteristic nonrelativistic $d$-wave
altermagnetic splitting.

\begin{figure}[t]
    \centering
    \includegraphics[width=\columnwidth]
    {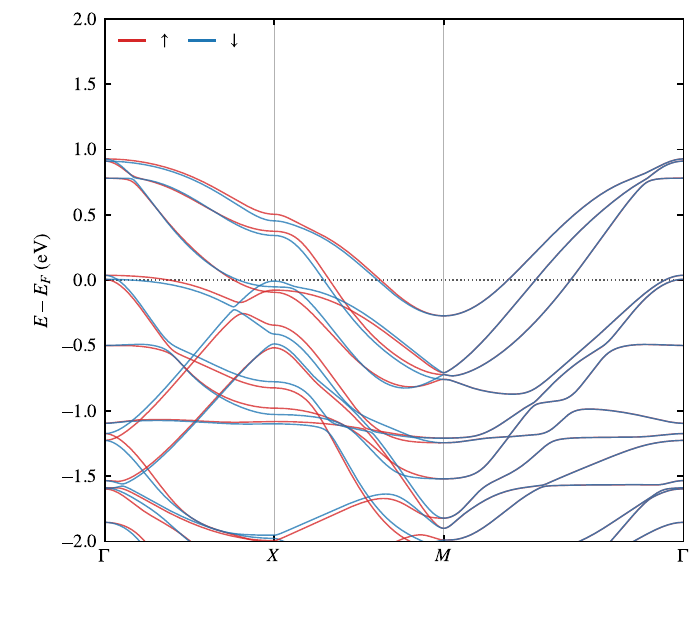}
    \caption{
    Spin-resolved non-SOC electronic band structure of bilayer
    Ni$_2$I$_4$ along $\Gamma$--$X$--$M$--$\Gamma$ in the energy
    range $-2 \leq E-E_F \leq 2$ eV. Red and blue curves denote
    the spin-up and spin-down bands, respectively, and the horizontal
    dotted line marks the Fermi level. The two spin channels coincide
    along $M$--$\Gamma$, whereas momentum-dependent spin splitting
    occurs along $\Gamma$--$X$ and $X$--$M$. Several bands intersect
    the Fermi level, demonstrating the metallic character of the
    system.
    }
    \label{fig:nosoc_bands}
\end{figure}

\begin{figure*}[t]
    \centering
    \includegraphics[width=0.98\textwidth]{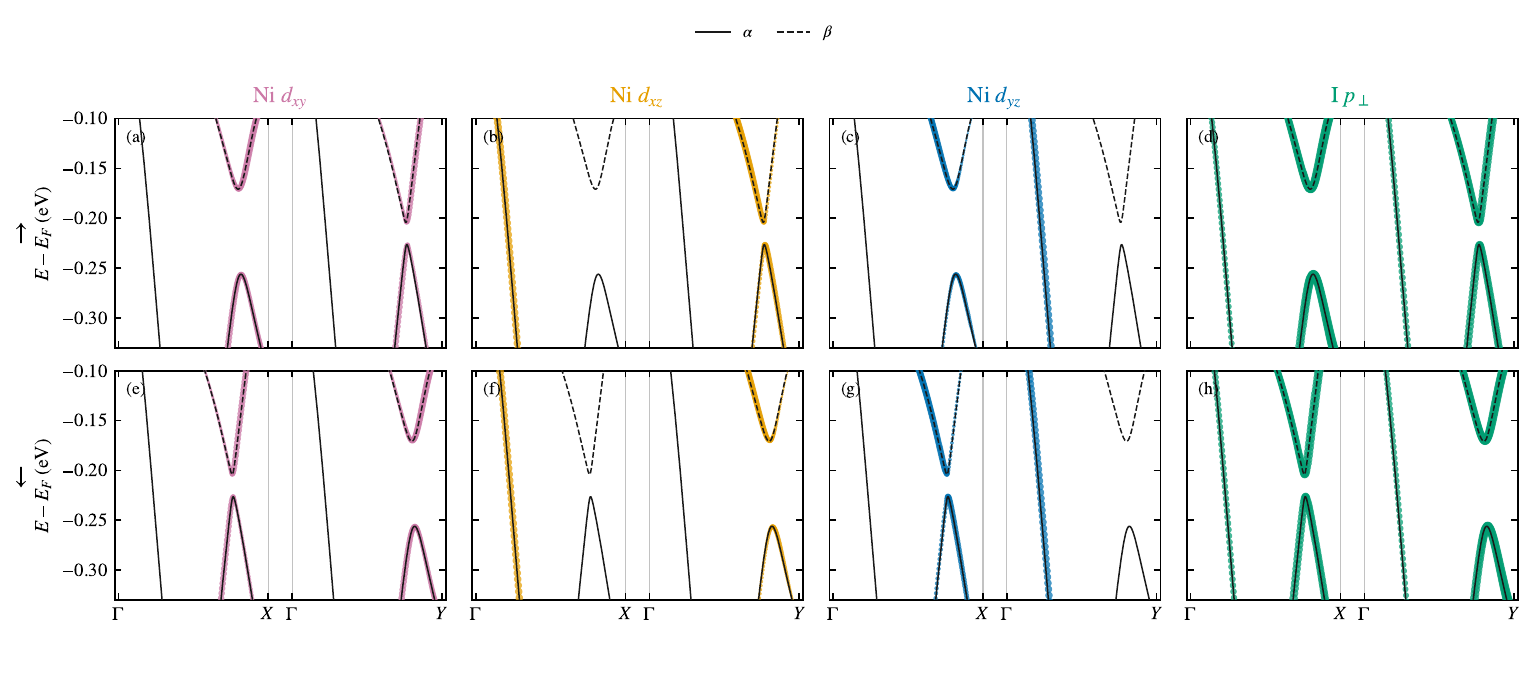}
    \caption{
Orbital-resolved non-SOC band structures along $\Gamma$--$X$ and $\Gamma$--$Y$, where $\alpha$ (solid curves) and $\beta$ (dashed curves) denote the two bands involved in the avoided crossing. The upper and lower rows correspond to the spin-up and spin-down channels, respectively, while the columns show the bilayer-summed Ni $d_{xy}$, Ni $d_{xz}$, Ni $d_{yz}$, and transverse I $p_{\perp}$ contributions. The marker area is proportional to the corresponding orbital weight. The $\Gamma$--$Y$ dispersions are generated from $\Gamma$--$X$ using the non-SOC spin-group relation, which interchanges the spin channels and the $d_{xz}$ and $d_{yz}$ orbital weights. The mixed Ni-$d$ and I-$p_{\perp}$ character around the avoided crossings near $-0.21$ eV indicates symmetry-allowed Ni--I orbital hybridization.
    }
    \label{fig:nosoc_fatbands}
\end{figure*}

The calculated non-SOC bands in Fig.~\ref{fig:nosoc_bands} confirm this behavior. Several bands cross the Fermi level, establishing the metallic character of bilayer Ni$_2$I$_4$. The opposite-spin branches coincide along $\Gamma$--$M$ but separate at generic momenta along $\Gamma$--$X$ and $X$--$M$, while the spin character is interchanged between the symmetry-related $\Gamma$--$X$ and $\Gamma$--$Y$ directions.

Along $\Gamma$--$X$, where opposite-spin splitting is
symmetry-allowed, the non-SOC band structure shows a pair of
nearby bands forming an avoided crossing in each spin channel
near $E-E_F\simeq-0.21$~eV. The DFT gaps are $87.1$ and
$23.3$~meV in the spin-up and spin-down channel, respectively.
The spin-reversing $C_{2(110)}$ symmetry maps these features
onto $\Gamma$--$Y$, exchanging the spin channel and the
$d_{xz}$/$d_{yz}$ orbital characters. Orbital projections show
substantial Ni $d_{xy}$, $d_{xz}$, and $d_{yz}$ character in
these bands, together with finite transverse I-$p$ weight.
The avoided crossings persist without SOC, establishing their
nonrelativistic origin. Their orbital composition points to
symmetry-allowed Ni--I hybridization as the mechanism opening
the gaps.


To determine the orbital origin of the low-energy features, Fig.~\ref{fig:nosoc_fatbands} presents the orbital-resolved $\alpha$ and $\beta$ bands where solid $\alpha$ and dashed $\beta$ curve denote the lower and higher energy branches of the avoided crossing respectivley. The marker areas is propertional to the projected orbital weight. Along $\Gamma$--$X$ and $\Gamma$--$Y$, focusing on the avoided crossings near $-0.21$ eV. The marker area represents the corresponding orbital weight. 
 
 The states near the avoided crossings have mixed Ni $d_{xy}$, $d_{xz}$, $d_{yz}$ character and iodine $5p_{\perp}$ character. Where $p_{\perp}$ denotes the in-plane iodine 5p orbital oriented perpendicular to their local Ni-I bonds contain mixed Ni $d_{xy}$, $d_{xz}$, $d_{yz}$, and transverse I $p_{\perp}$ character.

  Between the symmetry-related pairs $(\Gamma$--$X,\uparrow)\leftrightarrow(\Gamma$--$Y,\downarrow)$ and $(\Gamma$--$X,\downarrow)\leftrightarrow(\Gamma$--$Y,\uparrow)$, the $d_{xz}$ and $d_{yz}$ contributions are interchanged, while $d_{xy}$ is mapped onto itself. The simultaneous Ni-$d$ and I-$p_{\perp}$ contributions demonstrate that the avoided crossings originate from Ni--I orbital hybridization and are already present without SOC.

Motivated by tight-binding descriptions of layered altermagnets \cite{li2025ferrovalley,cheng2026realistic} and a Slater--Koster analysis of interlayer orbital hopping in sliding bilayers \cite{zhang2026halfmetal}, we constructed a local Slater--Koster (SK) tight-binding model \cite{slater1954} to identify the microscopic origin of the non-SOC avoided crossing. The model focuses on the two low-energy bands forming the crossing. The orbital-resolved DFT bands in Fig.~5 show that these states contain Ni $d_{xy}$, $d_{xz}$, and $d_{yz}$ character together with appreciable I $p_x/p_y$ weight on both physical layers. These orbitals therefore define the active basis of the model. The ligand orbitals are essential because a $d$-only description misses the Ni--I hybridization pathway evident in the fat bands.
Accordingly, each spin channel is described by a ten-orbital basis, and the non-SOC Hamiltonian is


\begin{align}
H_{\mathrm{NSOC}}(\bm k)&=H_{\uparrow}(\bm k)\oplus
H_{\downarrow}(\bm k),\nonumber\\
H_s(\bm k)&=
\begin{pmatrix}
h_L^s(\bm k) & T_{\perp}(\bm k)\\
T_{\perp}^{\dagger}(\bm k) & h_U^s(\bm k)
\end{pmatrix}.
\label{eq:sk_main_hamiltonian}
\end{align}

Here, $s=\uparrow,\downarrow$ denotes the spin index, and $H_s(\mathbf{k})$ represents the Hamiltonian for the corresponding spin channel. Each spin channel includes both layers. Their opposite magnetisation are represented by an exchange field that changes sign between layers.
 TThe lower-layer block is written as $h_L^s=h_0-s\Delta$, where
$h_0$ is the spin-independent intralayer Hamiltonian,
$s=\pm1$ labels the spin channel, and $\Delta$ is the
orbital-dependent on-site exchange matrix. The upper-layer
block is obtained from it through the antiunitary
altermagnetic operation $\mathcal{T}C_{2(110)}$.  This operation
interchanges the $x$ and $y$ directions, maps $d_{xz}$ to $d_{yz}$, and
reverses spin.  It consequently imposes

\begin{equation}
E_{n\uparrow}(k,0)=E_{n\downarrow}(0,k),\qquad
E_{n\downarrow}(k,0)=E_{n\uparrow}(0,k).
\label{eq:gx_gy_relation}
\end{equation}

\begin{figure}
\includegraphics[scale=0.5]{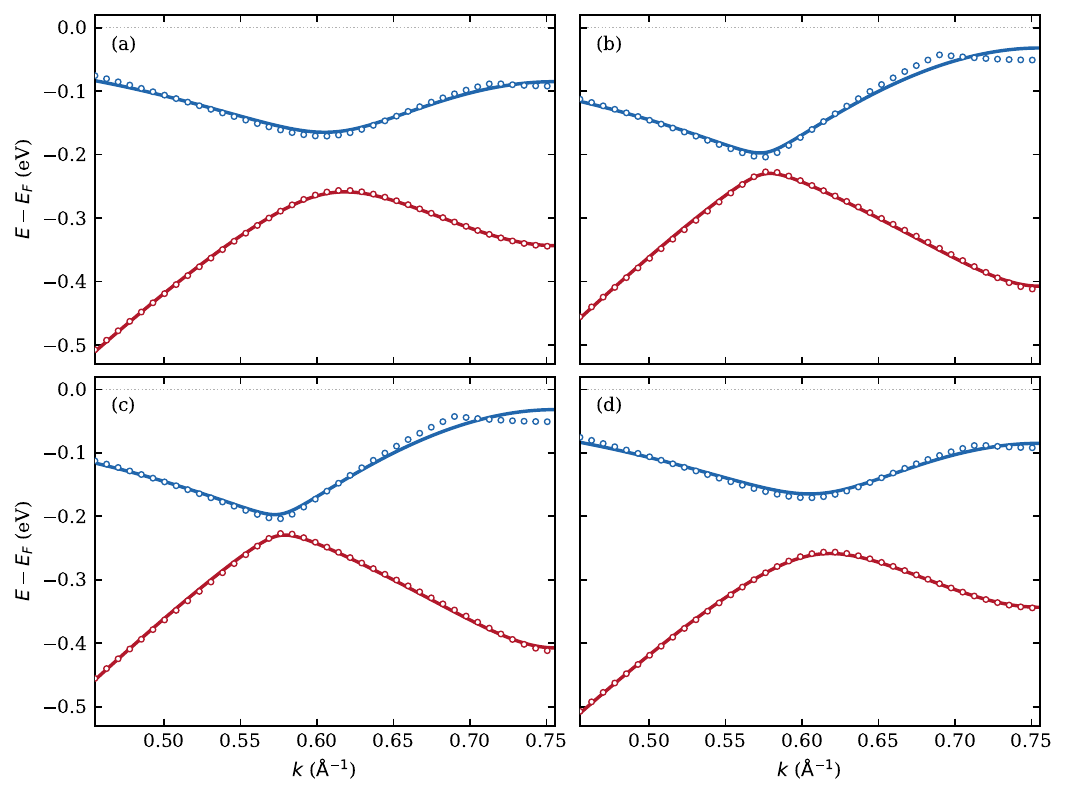}
\caption{Comparison between the non-SOC DFT bands and the symmetry-constrained Slater--Koster (SK) model in the local avoided-crossing region. Panels (a) and (b) show the spin-up and spin-down bands, respectively, along $\Gamma$--$X$, while panels (c) and (d) show the corresponding bands along $\Gamma$--$Y$. Open circles represent the DFT results, and solid curves represent the SK model. Red and blue distinguish the two electronic bands involved in the avoided crossing.}
\label{fig:sk_fit}

\end{figure}

Only the $\Gamma$--$X$ segment was used in the fit, while the corresponding $\Gamma$--$Y$ dispersion in Fig.~\ref{fig:sk_fit} follows from the symmetry relation in Eq.~(\ref{eq:gx_gy_relation}) without an independent fit. The matrix elements of $h_0$ and $T_{\perp}$ were constructed from the relaxed bond geometry using the standard $dd$, $pd$, and $pp$ Slater--Koster parameterization. The bond directions therefore determine the orbital couplings and their momentum dependence, while only the on-site energies, exchange splittings, and Slater--Koster hopping integrals were optimized. The detailed construction of the hopping matrices and the fitting procedure are provided in the Appendix.
The origin of the gap can be understood without considering the full
ten-orbital Hamiltonian of each spin channel. Near the crossing, one state
from each layer dominates, and the Hamiltonian reduces to
\begin{equation}
H_{\mathrm{eff}}^s(\bm k)=
\begin{pmatrix}
\varepsilon_L^s(\bm k) & V_s(\bm k)\\
V_s^*(\bm k) & \varepsilon_U^s(\bm k)
\end{pmatrix},\qquad
V_s=\langle\phi_L^s|T_{\perp}|\phi_U^s\rangle .
\label{eq:sk_main_two_level}
\end{equation}

If the two layers were uncoupled, $\varepsilon_L^s$ and
$\varepsilon_U^s$ would cross.  The allowed interlayer matrix element $V_s$
mixes the two states and opens a gap $2|V_s|$ at that crossing.  The SK
hopping itself is spin independent.  Nevertheless, staggered exchange gives
the two spin channel different orbital and layer compositions, so the same
interlayer operator produces different projected values of $V_s$ and hence
different gaps.

The constrained fit used the energies, orbital weights, and layer polarizations of the two DFT bands involved in the avoided crossing along $\Gamma$--$X$. The resulting SK bands are compared
with DFT in Fig.~6. Fig.~7 illustrates the orbital-hybridization pathways included in the SK model. The intralayer Ni $d_{xy}$--I $p_y$ and $d_{xy}$--I $p_x$ $pd\pi$ channels in Figs.~7(a) and 7(b) produce transverse I-$p$ weight in the layer-derived states. Figure~7(c) shows the interlayer Ni--I $dp$, I--I $pp$, and direct Ni--Ni $dd$ channels that couple these states within each global spin channel. To identify the origin of the unequal non-SOC gaps, we selectively suppressed individual interlayer hopping channels while keeping the onsite energies, antiferromagnetic exchange, and intralayer hoppings unchanged. Removing the complete interlayer block reduces both avoided-crossing gaps to below $0.1$~meV, establishing the role of interlayer hybridization within the fitted model.

\begin{table*}[t]
\centering
\caption{Orbital-projected contributions to the effective
interlayer coupling $V_s$ along $\Gamma$--$X$,
obtained from the fitted Slater--Koster model.
All values are given in meV. The contributions
are evaluated using a consistent orbital-phase
convention. The avoided-crossing gaps $\Delta_s$
are obtained from the effective two-band Hamiltonian.}
\label{tab:hybridization}

\begin{tabular}{llrr}
\hline\hline
Hopping channel & Orbital pathway
& $V_{\uparrow}$ & $V_{\downarrow}$ \\
\hline
$dd$ & Ni1 $d_{xy}$--Ni2 $d_{xy}$
& $-44.08$ & $-38.55$ \\

$dd$ & Ni1 $d_{yz}$--Ni2 $d_{yz}$
& $+25.28$ & $+37.41$ \\

$pd\pi$ & Ni1 $d_{xy}$--I4 $p_y$
& $-19.27$ & $-27.55$ \\

$pd\pi$ & Ni1 $d_{yz}$--I4 $p_y$
& $+17.68$ & $-13.96$ \\

$pp\pi$ & I2 $p_y$--I4 $p_y$
& $+66.09$ & $+59.28$ \\
\hline
Total $V_s$ & & $45.70$ & $16.63$ \\
Gap $\Delta_s$ & & $95.29$ & $33.29$ \\
\hline\hline
\end{tabular}
\end{table*}

The contributions of the individual hopping channels to the effective interlayer coupling along $\Gamma$--$X$ are summarized in Table~\ref{tab:hybridization}. The largest positive contribution arises from the I2 $p_y$--I4 $p_y$ $pp\pi$ hopping channel. In the spin-up channel, the two $pd\pi$ contributions have opposite signs and nearly cancel. In contrast, these contributions add in the spin-down channel and oppose the positive $pp\pi$ contribution, resulting in a smaller effective interlayer coupling. Consequently, the avoided-crossing gaps are approximately 95 and 33 meV for the spin-up and spin-down channels, respectively. These results demonstrate that the unequal gaps arise from differences in orbital composition and interference between hopping channels, even though the underlying hopping parameters are spin independent.


\begin{figure}[t]
    \centering
    \includegraphics[width=\columnwidth]
    {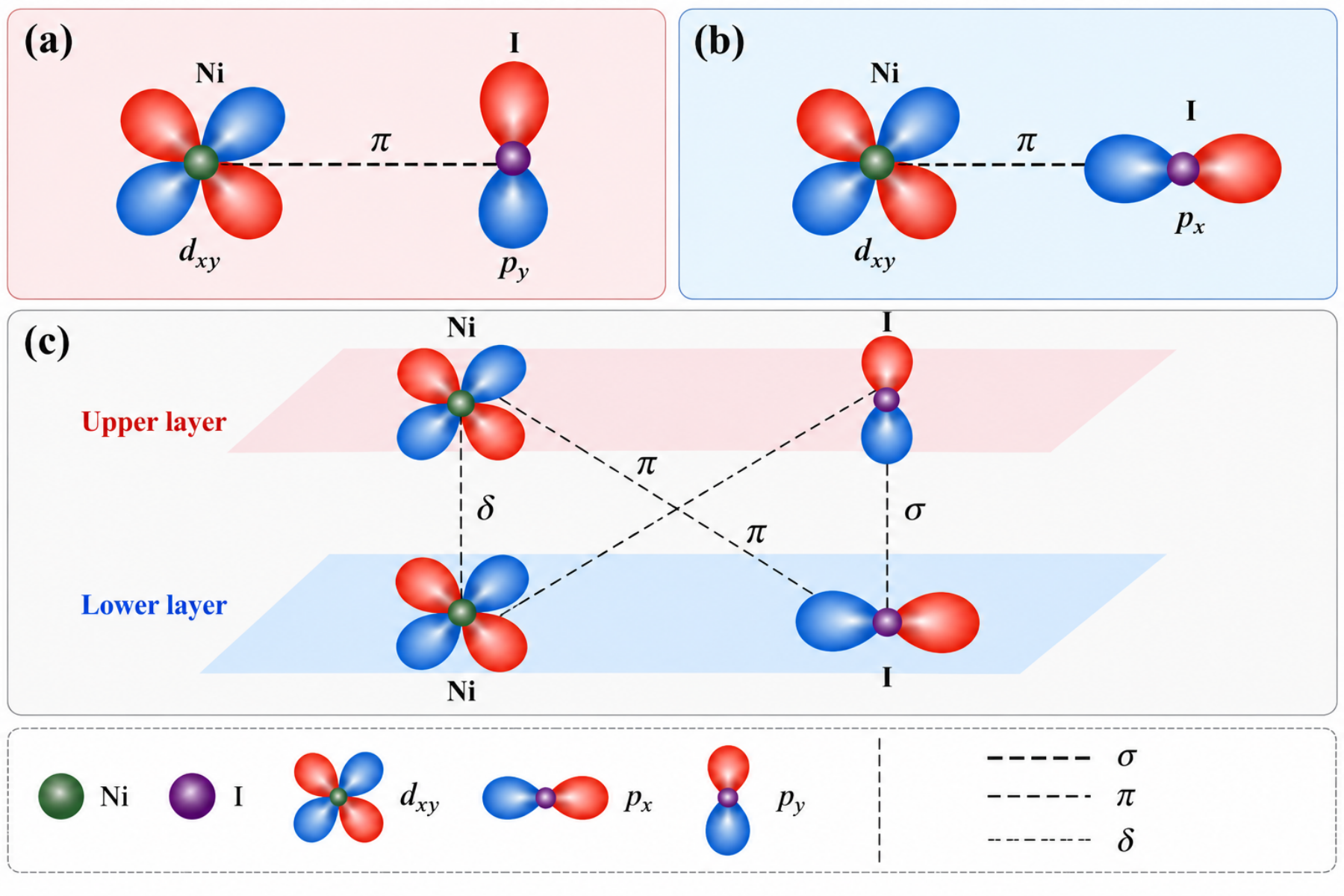}
    \caption{
    Schematic representation of the orbital-hybridization pathways relevant
    to the avoided crossing in bilayer Ni$_2$I$_4$.
    (a) Intralayer $d_{xy}$--$p_y$ and
    (b) $d_{xy}$--$p_x$ hybridization, representing the dominant Ni--I
    $pd\pi$ channels within each layer.
    (c) Interlayer coupling between the oppositely spin-polarized upper and
    lower layers through Ni--I ($d$--$p$), I--I ($p$--$p$), and weaker
    direct Ni--Ni ($d$--$d$) hopping channels. The corresponding
    Slater--Koster $\sigma$, $\pi$, and $\delta$ contributions are indicated
    schematically. Red and blue orbital lobes denote opposite orbital phases,
    while the arrows indicate the opposite spin polarization of the two
    magnetic layers.
    }
    \label{fig:orbital_hybridization}
\end{figure}

Interlayer electronic coupling in van der Waals layered systems is highly sensitive to the layer separation, which can significantly modify electronic hybridization and band structure~\cite{Hsu2022,Espejo2013}. Having established the role of interlayer hybridization in the avoided crossings, we further examine how their gaps depend on the interlayer coupling strength. 
 Increasing the overall interlayer hopping strength systematically enlarges the avoided-crossing gaps in both spin channels, as shown in Fig.~8(a). We then vary the physical interlayer separation in first-principles calculations and find that reducing the separation increases both gaps, whereas increasing it suppresses them [Fig.~8(b)]. The consistent trends obtained from both approaches further support the interlayer origin of the avoided crossings and demonstrate their sensitivity to layer separation.

\begin{figure}[t]
    \centering
    \includegraphics[width=0.95\columnwidth]
    {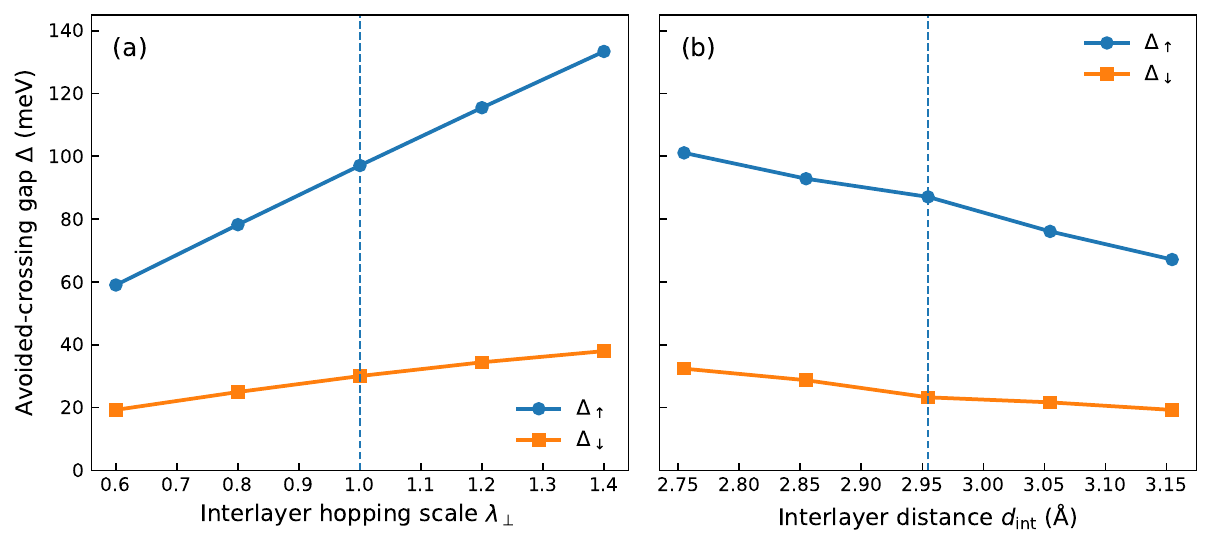}
    \caption{
    Evolution of the spin-resolved non-SOC avoided-crossing gap under variation
    of the interlayer coupling. (a) Slater--Koster tight-binding results obtained
    by scaling the interlayer hopping amplitudes by a factor
    $\lambda_{\perp}$ while keeping the intralayer parameters fixed.
    (b) First-principles results obtained by rigidly varying the physical
    interlayer distance $d_{\mathrm{int}}$. In both cases, stronger interlayer
    coupling leads to an increase in the avoided-crossing gaps for both spin
    channels, supporting the interlayer-hybridization origin of the gap.
    }
    \label{fig:interlayer_gap}
\end{figure}

The sensitivity of the avoided-crossing feature to the Hubbard correction was examined for $U_{\mathrm{eff}}=1$, 2, and 3 eV, as shown in Appendix Fig.~11. The avoided crossings persist with unequal spin-resolved gaps for $U_{\mathrm{eff}}=1$ and 2 eV, although their center shifts from approximately $-0.21$ to $-0.28$ eV. At $U_{\mathrm{eff}}=3$ eV, significant changes in the electronic band structure make the avoided-crossing feature no longer clearly identifiable. The reduced Slater--Koster model reproduces the unequal spin-resolved gaps obtained from first-principles calculations, with DFT values of 87.1 and 23.3 meV compared to 95.3 and 33.3 meV from the fitted model, respectively. 
Hall conductivities are evaluated using SOC-inclusive first-principles and Wannier-based calculations. The orbital basis, symmetry matrices, hopping parameters, fitting procedure, and model-validation results are provided in the Supplemental Material.

When SOC is included with the N\'eel vector oriented
along the out-of-plane $z$ direction, the system is described
by the magnetic space group $P\bar{4}'m'2$
(BNS No.~115.285), corresponding to the magnetic
point group $\bar{4}'m'2$~\cite{gallego2012magnetic}. The relativistic magnetic symmetry contains the unitary
operations $E$, $C_{2z}$, $C_{2(110)}$, and $C_{2(1\bar{1}0)}$, together with
the antiunitary operations $T\bar{4}_{z}^{\pm}$, $TM_x$, and $TM_y$.
In contrast to the non-SOC case, spin is no longer a conserved quantum
number and the electronic states acquire a mixed spin--orbital character.
Consequently, SOC modifies the band splittings and
avoided crossings near the Fermi level, as shown in
Fig.~9, while preserving the constraints imposed by the
relativistic magnetic group. In particular, the
antiunitary $\mathcal{T}\bar{4}_z$ symmetry relates
different regions of the Brillouin zone. Its implications
for the charge and spin Hall responses are discussed below.

\begin{figure}[t]
    \centering
    \includegraphics[width=0.48\textwidth]{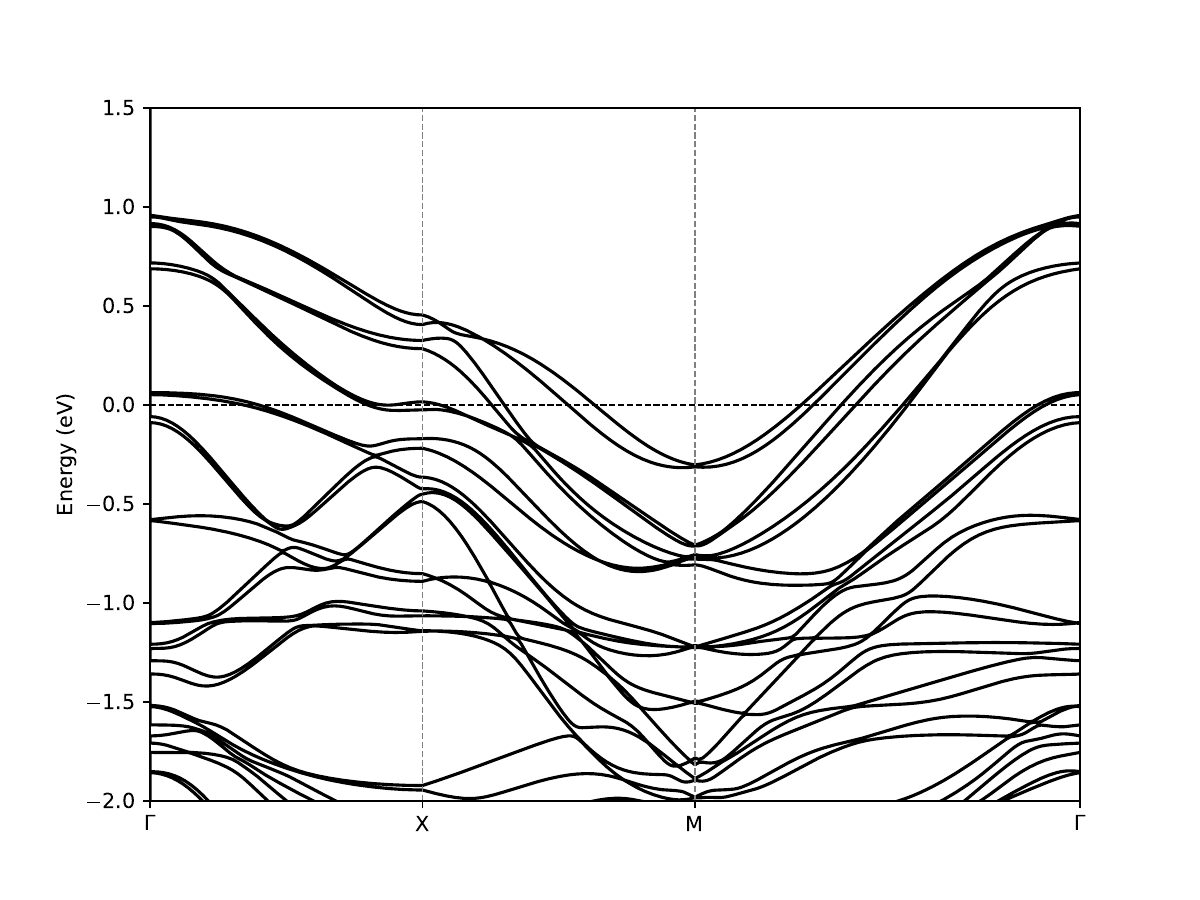}
    \caption{
    Relativistic electronic band structure of bilayer Ni$_2$I$_4$ for the
    N\'eel vector along the $z$ direction. The inclusion of spin--orbit
    coupling modifies the near-Fermi-level band splittings and avoided
    crossings while the electronic structure remains constrained by the
    magnetic space group $P\bar{4}'m'2$ and magnetic point group
    $\bar{4}'m'2$. The Fermi level is set to zero.
    }
    \label{fig:soc_band}
\end{figure}



To investigate the transverse spin transport properties of bilayer Ni$_2$I$_4$, we calculate the spin Hall conductivity using the SOC-inclusive Wannier Hamiltonian constructed from first-principles calculations. Within the intrinsic Kubo formalism, the spin Hall conductivity is determined
by the Brillouin-zone integral of the occupied spin Berry curvature
\cite{sinova2015,guo2008intrinsic}. We focus on the
$\sigma_{xy}^{z}$ component and calculate its dependence on the Fermi energy
within the rigid-band approximation, in which the Wannier Hamiltonian is
kept fixed while only the Fermi level and electronic occupation are varied.
A similar procedure has been widely employed to investigate the tunability
of the intrinsic spin Hall effect through carrier doping or electrostatic
gating \cite{prasad2020tunable}.

\begin{figure}[t]
    \centering
    \includegraphics[width=0.48\textwidth]{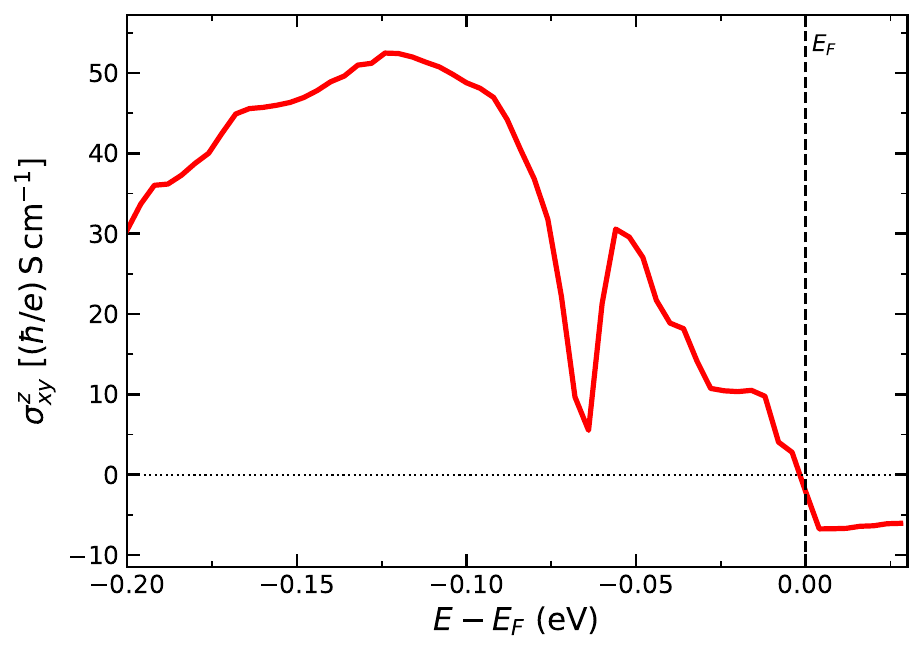}
    \caption{
    Fermi-energy dependence of the intrinsic spin Hall conductivity
    $\sigma_{xy}^{z}$ of bilayer Ni$_2$I$_4$, calculated from the
    SOC Wannier Hamiltonian within the rigid-band approximation.
    The equilibrium Fermi level is set to $E-E_F=0$.
    A pronounced enhancement of $\sigma_{xy}^{z}$ is observed upon
    lowering the Fermi energy toward the hole-doped side.
    The curve is calculated using a Kubo broadening of $\eta=1$ meV.
    }
    \label{fig:shc_fermi}
\end{figure}

As shown in Fig.~\ref{fig:shc_fermi}, $\sigma_{xy}^{z}$ is comparatively
small at the equilibrium Fermi level but increases substantially as the fermi energy is lowered. 
The calculated response is of the order of
$10^{1}$--$10^{2}\,(\hbar/e)\,\mathrm{S\,cm^{-1}}$ over the relevant
hole-doped energy range. The curve shown in Fig.~\ref{fig:shc_fermi} was
obtained using a Kubo broadening of $\eta=1$ meV.

The enhancement of the spin Hall conductivity toward the hole-doped side indicates a strong dependence of the transverse spin response on the Fermi level. Lowering the Fermi level changes the occupation of SOC-modified electronic states, which can alter the net spin Hall response. This behavior is consistent with previous studies reporting enhanced intrinsic spin Hall conductivity near SOC-hybridized or weakly avoided band crossings~\cite{guo2008intrinsic,prasad2020tunable}.

\section{Conclusion}

In summary, bilayer Ni$_2$I$_4$ exhibits the characteristic nonrelativistic
spin splitting of an A-type altermagnet, with symmetry-protected degeneracy
along the Brillouin-zone diagonals and spin splitting along
$\Gamma$--$X$ and $\Gamma$--$Y$. Our main microscopic result is that the
low-energy avoided crossing is generated by spin-independent interlayer
hybridization between Ni-$3d$/I-$5p$-derived states, while staggered exchange
produces unequal spin-resolved gaps by modifying their orbital and layer
composition. This interpretation is further confirmed by both tight-binding
and first-principles calculations, which show that the avoided-crossing gaps
increase under stronger interlayer coupling and decrease as the layers seperation is increased.
 With SOC, magnetic symmetry suppresses the net linear anomalous Hall
response, whereas a finite spin Hall conductivity survives and is strongly
enhanced on the hole-doped side. These results identify interlayer coupling
and Fermi-level tuning as effective routes for controlling the electronic
and spin-transport properties of bilayer altermagnets.


\begin{acknowledgments}

This study received financial support from the Anusandhan National Research
Foundation (ANRF), Government of India, under Grant No.~CRG/2022/006419,
and from the Council of Scientific and Industrial Research--Human Resource
Development Group (CSIR-HRDG) via the ASPIRE Grant
No.~03WS(006)/2023-24/EMR-II/ASPIRE. The authors also acknowledge financial
assistance from the Department of Science and Technology (DST) under the
DST-FIST Project No.~SR/FST/PSI/2017/5(C), to the Department of Physics
at VNIT Nagpur. The authors express their sincere thanks to VNIT Nagpur
for providing the computational facilities and infrastructure essential
for this work. PS acknowledges the High-Performance Computing (HPC)
support from NPSF C-DAC Pune. ASJ is also grateful to the Ministry of
Human Resource Development (MHRD), Government of India, for the institute
fellowship.
\end{acknowledgments}

\clearpage
\bibliography{references_new}

\clearpage

\section*{Appendix}
\section*{Slater--Koster model: construction and validation}
\label{sec:supp_sk}

\subsection{Basis and block structure}

Spin is a good quantum number before spin--orbit coupling (SOC).  For each
global spin $s=\pm1$, the ordered basis is

\begin{equation}
\begin{split}
\mathcal B_s={}&(
d_{xy}^{\mathrm{Ni}_1},d_{xz}^{\mathrm{Ni}_1},
d_{yz}^{\mathrm{Ni}_1},p_x^{\mathrm{I}_1},p_y^{\mathrm{I}_2},\\
&d_{xy}^{\mathrm{Ni}_2},d_{xz}^{\mathrm{Ni}_2},
d_{yz}^{\mathrm{Ni}_2},p_x^{\mathrm{I}_3},p_y^{\mathrm{I}_4})\otimes|s\rangle .
\end{split}
\label{eq:sk_basis}
\end{equation}

Here, $\mathrm{Ni}_1$ and $\mathrm{Ni}_2$ belong to the lower and upper physical layers, respectively. The retained I $p$ orbitals are oriented transverse to their Ni--I bonds: $p_x$ occurs on the $y$-directed ligand sites and $p_y$ on the $x$-directed sites. Orbital-resolved first-principles calculations identify these as the dominant ligand $pd\pi$ channels near the avoided crossings. Other orbital contributions are not explicitly included in the reduced basis. Therefore, the fitted Slater--Koster model is intended to describe the local electronic structure around the avoided crossings rather than the complete DFT band structure.

The full non-SOC Hamiltonian is $20\times20$,

\begin{align}
H_{\mathrm{NSOC}}(\bm k)&=H_{+}(\bm k)\oplus H_{-}(\bm k),
\label{eq:supp_nonsoc}\\
H_s(\bm k)&=
\begin{pmatrix}
h_L^s(\bm k)&T_\perp(\bm k)\\
T_\perp^\dagger(\bm k)&h_U^s(\bm k)
\end{pmatrix},
\label{eq:supp_spin_block}
\end{align}

where every layer block is $5\times5$.  For the reference layer,

\begin{equation}
h_0(\bm k)=
\begin{pmatrix}
h_d^{3\times3}(\bm k)&h_{dp}^{3\times2}(\bm k)\\
h_{dp}^{\dagger}(\bm k)&h_p^{2\times2}(\bm k)
\end{pmatrix},
\qquad
h_L^s(\bm k)=h_0(\bm k)-s\Delta,
\label{eq:supp_reference_layer}
\end{equation}

with
$\Delta=\mathrm{diag}(\Delta_{xy},\Delta_{xz},\Delta_{yz},0,0)$.
Thus, both layers are explicitly present in each spin channel, and the
antiferromagnetic order is represented by the opposite sign of the exchange
field on the two symmetry-related layers.

\subsection{Spin-group constraint}

The upper layer is not parameterized independently.  It is generated through
the orbital representation of $\mathcal{T}C_{2(110)}$,

\begin{equation}
h_U^s(k_x,k_y)=U_{110}
\left[h_0(-k_y,-k_x)+s\Delta\right]^*U_{110}^{\dagger},
\label{eq:supp_upper}
\end{equation}

where, in the five-orbital ordering of one layer,

\begin{equation}
U_{110}=
\begin{pmatrix}
1&0&0&0&0\\
0&0&-1&0&0\\
0&-1&0&0&0\\
0&0&0&0&1\\
0&0&0&1&0
\end{pmatrix}.
\label{eq:supp_u110}
\end{equation}

The operation exchanges $d_{xz}\leftrightarrow d_{yz}$ and the two retained ligand channels. Combined with spin reversal under time reversal, this leads to the following relations:

\begin{equation}
\begin{aligned}
E_{n\uparrow}(k,0) &= E_{n\downarrow}(0,k),\\
E_{n\downarrow}(k,0) &= E_{n\uparrow}(0,k).
\end{aligned}
\label{eq:supp_gx_gy}
\end{equation}

Thus, the electronic bands along $\Gamma$--$Y$ are obtained from the symmetry relations of the $\Gamma$--$X$ bands without introducing additional fitting parameters.

\subsection{Geometry-based Slater--Koster matrices}

We construct the hopping matrices using the two-center
Slater--Koster (SK) parametrization \cite{slater1954}.
For every retained bond vector $\bm R$, the bond-aligned SK
matrix is rotated to the crystallographic axes and Bloch summed,
\begin{equation}
t_{\alpha\beta}(\bm k)=
\sum_{\bm R}t_{\alpha\beta}(\bm R)e^{i\bm k\cdot\bm R}.
\label{eq:supp_bloch_sum}
\end{equation}

For the I $p$ orbitals,

\begin{equation}
t_{pp}(\hat{\bm{R}})
=
V_{pp\pi}\mathbb{I}
+
\left(V_{pp\sigma}-V_{pp\pi}\right)
\hat{\bm{R}}\hat{\bm{R}}^{\mathsf{T}}.
\label{eq:supp_pp}
\end{equation}
For the Ni $d$ orbitals, the corresponding expression is

\begin{equation}
t_{dd}(\hat{\bm R})=D^{(2)}(\hat{\bm R})
\operatorname{diag}(V_{dd\delta},V_{dd\pi},V_{dd\sigma},
V_{dd\pi},V_{dd\delta})D^{(2)\dagger}(\hat{\bm R}),
\label{eq:supp_dd}
\end{equation}

The \(pd\) hopping block is constructed analogously using the Slater–Koster parameters \(V_{pd\sigma}\) and \(V_{pd\pi}\). The relaxed atomic geometry determines the bond-direction cosines and the corresponding Bloch phase factors. The retained hopping paths include axial and diagonal intralayer Ni–Ni bonds, intralayer Ni–I and I–I bonds, vertical interlayer Ni–Ni and I–I bonds, and the shortest oblique interlayer Ni–I and I–I bonds. In the absence of spin–orbit coupling (SOC), the hopping terms conserve spin with respect to a fixed global quantization axis, and no spin-flip hopping is introduced. The model employs an orthonormal orbital basis, with \(S(\mathbf{k})=\mathbb{I}\), and no independent nonorthogonal overlap matrix is fitted. Throughout this work, the term “SK overlap” refers to geometry-dependent Slater–Koster hybridization rather than an explicitly evaluated orbital overlap integral.

%
%
%
%
%

\subsection{Parameter fitting and validation}
The SK parameters were fitted to the two DFT bands involved in the avoided crossing. Within the effective two-state model, the band separation $g=E_2-E_1$ and normalized lower-band layer polarization $P=W_L-W_U$ yield

\begin{equation}
\delta=\varepsilon_L-\varepsilon_U=-Pg,
\qquad
|V|=\frac{g}{2}\sqrt{1-P^2}.
\label{eq:supp_reconstruction}
\end{equation}

The intralayer parameters and staggered exchange were fitted to the DFT dispersions and orbital weights, followed by optimization of the spin-independent interlayer SK parameters against $|V|$.

\input{Ni2I4_SK_parameter_table.tex}

The model yields an energy RMSE of $4.88$~meV. The DFT minimum gaps of $87.1$ and $23.3$~meV are reproduced as $95.3$ and $33.3$~meV, respectively. The model is restricted to the local non-SOC hybridization mechanism, while SOC transport properties are calculated independently using relativistic DFT--Wannier methods.
\begin{figure*}[t]
    \centering
    \includegraphics[width=0.95\textwidth]{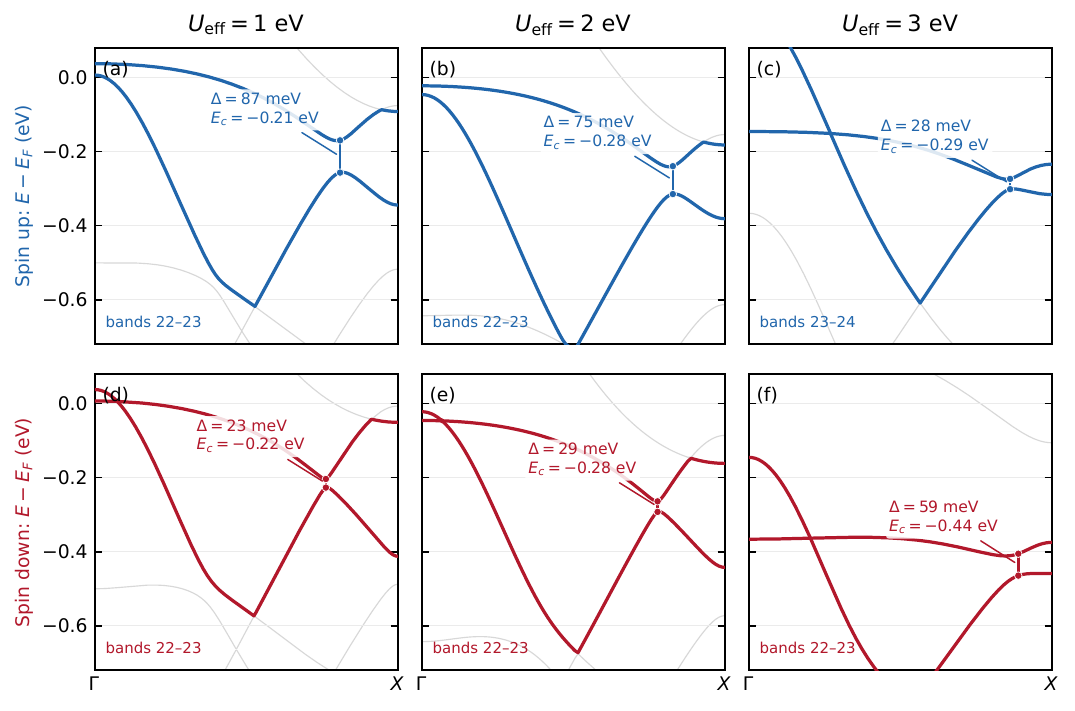}
    \caption{
    Dependence of the non-SOC bands along $\Gamma$--$X$ on the effective
    Hubbard parameter $U_{\mathrm{eff}}$. The upper and lower rows show the
    spin-up and spin-down channels, respectively. The bands participating
    in the near-$X$ avoided-crossing feature are highlighted, while the
    remaining bands are shown in gray. The marked values denote the sampled
    minimum direct gaps and their center energies. The feature remains
    between bands 22 and 23 for $U_{\mathrm{eff}}=1$ and $2$~eV. At
    $U_{\mathrm{eff}}=3$~eV, the change of the participating band indices
    and the separation of the spin-resolved center energies demonstrate
    substantial band reordering.
    }
    \label{fig:U_dependence_nonSOC}
\end{figure*}

\end{document}

%% file: orbital_new1_t
\begin{picture}(0,0)%
\includegraphics{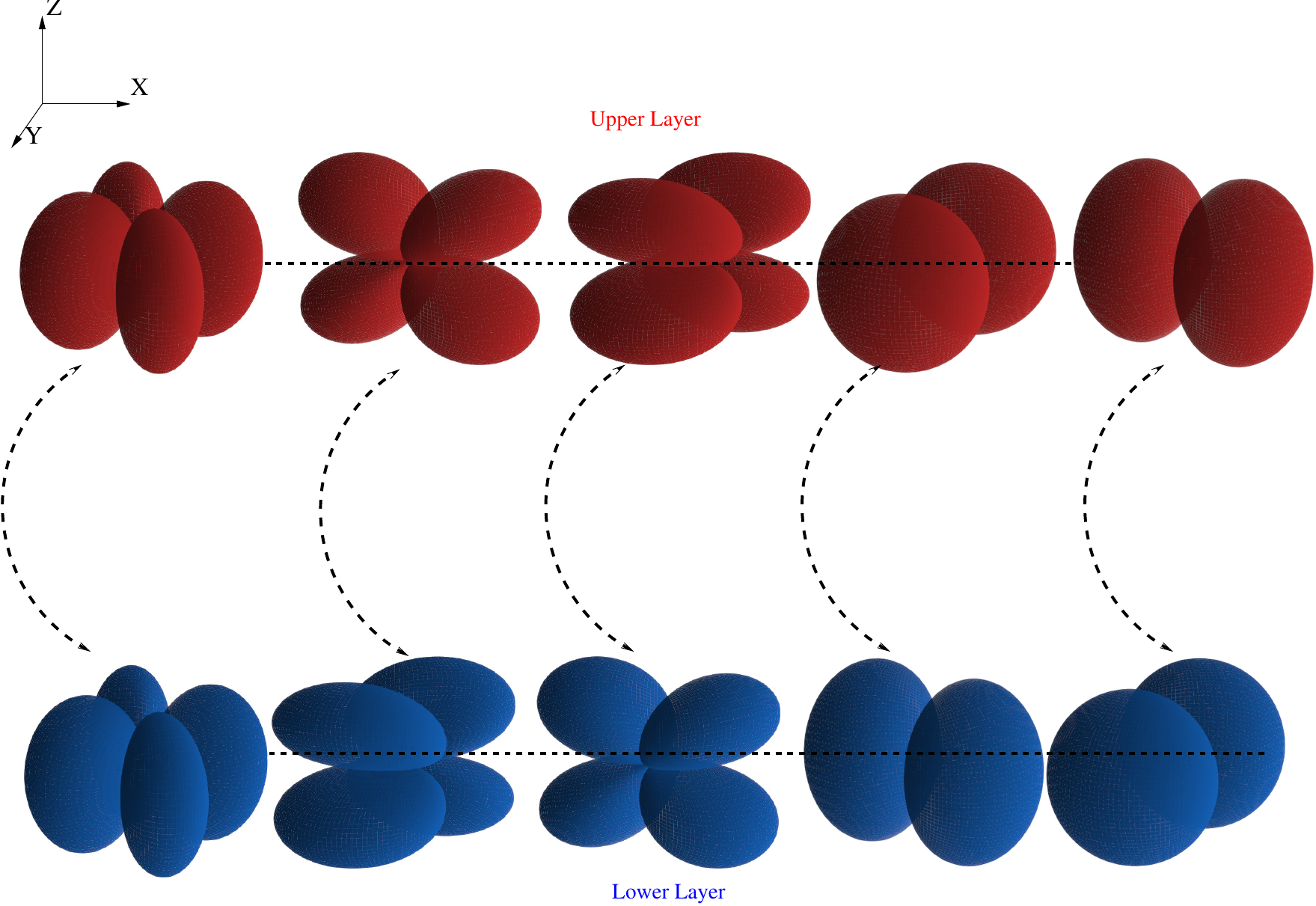}%
\end{picture}%
\setlength{\unitlength}{4144sp}%
\begingroup\makeatletter\ifx\SetFigFont\undefined%
\gdef\SetFigFont#1#2#3#4#5{%
  \reset@font\fontsize{#1}{#2pt}%
  \fontfamily{#3}\fontseries{#4}\fontshape{#5}%
  \selectfont}%
\fi\endgroup%
\begin{picture}(13390,9214)(201,-8495)
\put(4816,-3256){\makebox(0,0)[lb]{\smash{{\SetFigFont{14}{16.8}{\familydefault}{\mddefault}{\updefault}{\color[rgb]{1,0,0}$-d_{xz}$}%
}}}}
\put(9631,-3301){\makebox(0,0)[lb]{\smash{{\SetFigFont{14}{16.8}{\familydefault}{\mddefault}{\updefault}{\color[rgb]{1,0,0}$p_{y}$}%
}}}}
\put(12556,-3256){\makebox(0,0)[lb]{\smash{{\SetFigFont{14}{16.8}{\familydefault}{\mddefault}{\updefault}{\color[rgb]{1,0,0}$p_{x}$}%
}}}}
\put(7066,-3256){\makebox(0,0)[lb]{\smash{{\SetFigFont{14}{16.8}{\familydefault}{\mddefault}{\updefault}{\color[rgb]{1,0,0}$-d_{yz}$}%
}}}}
\put(1531,-3301){\makebox(0,0)[lb]{\smash{{\SetFigFont{14}{16.8}{\familydefault}{\mddefault}{\updefault}{\color[rgb]{1,0,0}$d_{xy}$}%
}}}}
\put(451,-4381){\makebox(0,0)[lb]{\smash{{\SetFigFont{14}{16.8}{\familydefault}{\mddefault}{\updefault}{\color[rgb]{0,0,0}$TC_{2(110)}$}%
}}}}
\put(3646,-4336){\makebox(0,0)[lb]{\smash{{\SetFigFont{14}{16.8}{\familydefault}{\mddefault}{\updefault}{\color[rgb]{0,0,0}$TC_{2(110)}$}%
}}}}
\put(5896,-4381){\makebox(0,0)[lb]{\smash{{\SetFigFont{14}{16.8}{\familydefault}{\mddefault}{\updefault}{\color[rgb]{0,0,0}$TC_{2(110)}$}%
}}}}
\put(8551,-4336){\makebox(0,0)[lb]{\smash{{\SetFigFont{14}{16.8}{\familydefault}{\mddefault}{\updefault}{\color[rgb]{0,0,0}$TC_{2(110)}$}%
}}}}
\put(11431,-4336){\makebox(0,0)[lb]{\smash{{\SetFigFont{14}{16.8}{\familydefault}{\mddefault}{\updefault}{\color[rgb]{0,0,0}$TC_{2(110)}$}%
}}}}
\put(4501,-5776){\makebox(0,0)[lb]{\smash{{\SetFigFont{14}{16.8}{\familydefault}{\mddefault}{\updefault}{\color[rgb]{0,0,1}$d_{yz}$}%
}}}}
\put(6706,-5866){\makebox(0,0)[lb]{\smash{{\SetFigFont{14}{16.8}{\familydefault}{\mddefault}{\updefault}{\color[rgb]{0,0,1}$d_{xz}$}%
}}}}
\put(9361,-5911){\makebox(0,0)[lb]{\smash{{\SetFigFont{14}{16.8}{\familydefault}{\mddefault}{\updefault}{\color[rgb]{0,0,1}$p_{x}$}%
}}}}
\put(12196,-5911){\makebox(0,0)[lb]{\smash{{\SetFigFont{14}{16.8}{\familydefault}{\mddefault}{\updefault}{\color[rgb]{0,0,1}$p_{y}$}%
}}}}
\put(1171,-5821){\makebox(0,0)[lb]{\smash{{\SetFigFont{14}{16.8}{\familydefault}{\mddefault}{\updefault}{\color[rgb]{0,0,1}$d_{xy}$}%
}}}}
\end{picture}%

%% file: Ni2I4_SK_parameter_table.tex

\begin{table*}[t]
\caption{Effective parameters of the local non-SOC Slater--Koster model in
eV.  Hopping signs follow the orbital phases in Eq.~(\ref{eq:sk_basis}).}
\label{tab:sk_parameters}
\centering
\scriptsize
\setlength{\tabcolsep}{3.8pt}
\begin{tabular*}{\textwidth}{@{\extracolsep{\fill}}lr lr lr lr@{}}
\toprule
\multicolumn{8}{l}{\textit{On-site energies and layer-staggered exchange}}\\
Parameter & Value & Parameter & Value & Parameter & Value & Parameter & Value\\
\midrule
$\epsilon_{d_{xy}}$ & $-2.900153$ &
$\epsilon_{d_{xz}}$ & $-0.845019$ &
$\epsilon_{d_{yz}}$ & $-0.897092$ &
$\epsilon_{p_x}$ & $-1.157065$\\
$\epsilon_{p_y}$ & $-1.076955$ &
$\Delta_{d_{xy}}$ & $0.558567$ &
$\Delta_{d_{xz}}$ & $0.576346$ &
$\Delta_{d_{yz}}$ & $0.596219$\\
\midrule
\multicolumn{8}{l}{\textit{Intralayer Ni--Ni, Ni--I, and I--I hopping}}\\
$V_{dd\pi}^{x}$ & $0.325445$ &
$V_{dd\delta}^{x}$ & $0.031213$ &
$V_{dd\pi}^{y}$ & $0.326440$ &
$V_{dd\delta}^{y}$ & $0.044651$\\
$V_{dd\sigma}^{\mathrm{diag}}$ & $-0.119300$ &
$V_{dd\pi}^{\mathrm{diag}}$ & $-0.102606$ &
$V_{dd\delta}^{\mathrm{diag}}$ & $-0.047038$ &
$V_{pd\sigma}^{\parallel}$ & $-0.743791$\\
$V_{pd\pi}^{\parallel}$ & $0.860403$ &
$V_{pp\sigma}^{\parallel}$ & $-0.374421$ &
$V_{pp\pi}^{\parallel}$ & $-0.048105$ & & \\
\midrule
\multicolumn{8}{l}{\textit{Interlayer hopping}}\\
$V_{dd\pi}^{\perp}$ & $-0.166572$ &
$V_{dd\delta}^{\perp}$ & $-0.200000$ &
$V_{pp\pi}^{\mathrm{vert}}$ & $0.115221$ &
$V_{pd\sigma}^{\perp}$ & $-0.120000$\\
$V_{pd\pi}^{\perp}$ & $-0.084415$ &
$V_{pp\sigma}^{\perp}$ & $0.150000$ &
$V_{pp\pi}^{\perp}$ & $-0.040000$ & & \\
\bottomrule
\end{tabular*}

\vspace{0.35em}
\begin{minipage}{0.98\textwidth}
\footnotesize
The entries are effective parameters of the projected two-band window rather
than unique atomic integrals.  In particular,
$V_{dd\delta}^{\perp}$ reaches its fitting bound; the robust fitted quantity
is the projected hybridization $V_s(\bm k)$ together with the resulting gaps,
dispersion, and orbital/layer character.
\end{minipage}
\end{table*}